\documentclass[aps,twocolumn,showpacs,superscriptaddress,citeautoscript,prb,floatfix, 10pt]{revtex4-2}
\usepackage{bm}
\usepackage{graphicx}
\usepackage{amsmath,amssymb}
\usepackage{amsfonts}
\usepackage{color}
\usepackage{siunitx}
\usepackage{physics}
\usepackage{bbm}
\usepackage[normalem]{ulem}
\usepackage{cancel}

\AtBeginDocument{\RenewCommandCopy\qty\SI}

\newcommand{\NIPR}{\mathcal{P}}

\begin{document}

\title{Spectral localizer versus winding marker in the disordered Su-Schrieffer-Heeger chain}

\author{Dunkan Mart\'inez}
\email[Corresponding author: ]{dunmar01@ucm.es}
\affiliation{GISC, Departamento de F\'isica de Materiales, Universidad Complutense de Madrid, Spain}
\affiliation{Centre for Scientific Computing and Department of Physics, University of Warwick, Coventry CV4 7AL, United Kingdom}

\author{Alexander L\'opez}
\affiliation{GISC, Departamento de F\'isica de Materiales, Universidad Complutense de Madrid, Spain}
\affiliation{Institute for Theoretical Physics, University of Regensburg, D-93040
Regensburg, Germany }
\affiliation{Escuela Superior Polit\'ecnica del Litoral, ESPOL, Departamento de F\'isica, Facultad de Ciencias Naturales y Matem\'aticas, Campus Gustavo Galindo Km. 30.5 Via Perimetral, P. O. Box 09-01-5863, Guayaquil, Ecuador}

\author{Rodrigo P. A. Lima}
\affiliation{GISC \& InterTEP, Departamento de F\'{\i}sica,
Facultad de Ciencias Ambientales y Bioqu\'{\i}mica, Universidad de
Castilla-La Mancha, 45071 Toledo, Spain}
\affiliation{GFTC, Instituto de F\'{\i}sica, Universidade Federal de Alagoas, Macei\'{o} AL 57072-970, Brazil}

\author{Pedro Orellana}
\affiliation{Departamento de F\'{\i}sica, Universidad T\'{e}cnica Federico Santa Mar\'{\i}a, Casilla 110 V, Valpara\'{\i}so, Chile}

\author{Francisco Dom\'inguez-Adame}
\affiliation{GISC, Departamento de F\'isica de Materiales, Universidad Complutense de Madrid, Spain}

\author{Rudolf A. R\"{o}mer}
\affiliation{Centre for Scientific Computing and Department of Physics, University of Warwick, Coventry CV4 7AL, United Kingdom}

\begin{abstract}

Real-space topological markers are essential to characterize topological phases in systems without translational invariance. We compare two of them, the spectral localizer and the winding marker, in the disordered Su-Schrieffer-Heeger chain, considering both hopping disorder, which preserves chiral symmetry, and on-site disorder, which breaks it. Both diagnostics yield consistent results in the clean limit and in the presence of hopping disorder, including disorder-induced topological phases in the nominally trivial regime. The spectral localizer is computationally less demanding and offers an intrinsic measure of robustness through its localizer gap. For on-site disorder, the localizer signature remains reliable as long as the chirality breaking disorder is small compared with the localizer gap; beyond this point, it returns integer values that do not correspond to any real topological phase. A statistical model of these failures provides a practical reliability threshold for the localizer gap, showing the limitations of applying the spectral localizer beyond its symmetry class.

\end{abstract}
\maketitle

\section{Introduction}\label{section1}

Since the discovery of the integer quantum Hall effect~\cite{vonKlitzing1980} and its interpretation in terms of a topological invariant~\cite{TKNN1982}, topology has become a central organizing principle of condensed matter physics. The prediction and observation of the quantum spin Hall effect~\cite{KaneMele2005,BHZ2006,Konig2007} and of three-dimensional topological insulators~\cite{Hsieh2008} triggered an intense research effort on topological materials~\cite{HasanKane2010,QiZhang2011}, driven both by fundamental questions and by potential applications in low-dissipation electronics and spintronics~\cite{Pesin2012}, topological quantum computation~\cite{Nayak2008} and photonics~\cite{Ozawa2019}. These phases are characterized by topological invariants that take integer values and are organized by symmetry and dimensionality in the tenfold classification scheme~\cite{Schnyder2008,Kitaev2009}. The invariants cannot change under perturbations that preserve the protecting symmetries and do not close the bulk gap. In addition, their magnitude sets the number of protected boundary states, according to the bulk--boundary correspondence \cite{HasanKane2010}. This robustness allows topological phases to withstand moderate disorder. However, since topological invariants are usually defined in momentum space, disorder-induced breaking of translational invariance makes the crystal momentum ill-defined, requiring a real-space formulation instead. Real-space markers, such as the Bott index~\cite{LoringHastings2010}, the local Chern marker~\cite{Bianco2011} and the real-space winding number of chiral chains~\cite{MondragonShem2014,SongProdan2014,LinKeLee2021}, fill this gap, but all of them rely on the Fermi projection and hence on the full eigendecomposition of the Hamiltonian.

The spectral localizer (SL)~\cite{Loring2015, Loring2017, Loring2020} provides an alternative framework. It combines the Hamiltonian and the position operator into a single Hermitian matrix whose signature yields the topological marker without any spectral calculation~\cite{LozanoViesca2019}. Its eigenvalue closest to zero, the localizer gap, measures the robustness of the result~\cite{CerjanLoring2022, CerjanLoring2024}. Both quantities can be obtained without diagonalizing the localizer via Sylvester's law of inertia~\cite{Sylvester1852}. This makes the SL computationally cheaper than markers based on the Fermi projection~\cite{CerjanLoring2022, CerjanLoring2024} across sparse tight-binding models, reaching linear scaling in one-dimensional chains with nearest-neighbor hopping, as discussed below. The SL has been rigorously connected to the mobility-gap regime~\cite{LozanoViesca2019, Stoiber2025} and to local spectral gaps~\cite{CerjanSchulzBaldes2026}, extended to approximate symmetries~\cite{Doll2020}, and applied to metals~\cite{CerjanLoring2022, FrancaGrushin2024}, photonic systems~\cite{CerjanLoring2024}, Floquet systems~\cite{Ghosh2024} and time-quasiperiodic Majorana modes~\cite{Qi2024}. Recently, the Chern marker and the winding marker (WM) have been shown to be obtainable from the localizer index in a suitable limit~\cite{Jezequel2026}.

The Su-Schrieffer-Heeger (SSH) chain~\cite{SSH1979, Asboth2016} is the natural test-bed for examining the validity of these topological markers in one dimension. Hopping disorder preserves chiral symmetry and the winding number remains quantized until the localization length, at zero energy, diverges~\cite{MondragonShem2014, SongProdan2014}; it can even drive a trivial chain into a topological phase~\cite{Li2009, Groth2009, Meier2018}. On-site disorder, instead, breaks chiral symmetry and leaves no strong invariant in one dimension~\cite{Schnyder2008, Kitaev2009}, although the chiral character of the bound states survives under weak disorder~\cite{Scollon2020}. These contrasting roles have recently been analyzed with the real-space winding number in Ref.~\cite{Hilke2026}.

In this work, we compare the SL and the WM in the disordered SSH chain, considering both hopping and on-site disorder. We find that both diagnostics are equivalent as long as the protecting symmetry is preserved, or only weakly broken compared with the localizer gap. Beyond this regime of validity, however, the~SL must be used with care: since the signature is an integer by construction, it keeps returning integer values even when the symmetry
is broken, and these values need not correspond to any topological phase. We quantify this breakdown and provide a practical reliability criterion based on the localizer gap. The paper is organized as follows: Sec.~\ref{sec:section2} introduces the model and both diagnostics, Secs.~\ref{sec:section4} and~\ref{sec:section5} discuss the clean and disordered chains, Sec.~\ref{sec:error_fit} analyzes statistically the failures of the SL and derives a reliability threshold for the localizer gap, and Sec.~\ref{sec:conclusions} presents the main conclusions of the work.

\section{Model and methods}\label{sec:section2}

\subsection{The Disordered SSH Model}

We consider an SSH chain of $N=500$ dimers, unless stated otherwise, whose Hamiltonian can be written as
\begin{align}
    H_\mathrm{SSH} &= \sum_{\ell=1}^N (\varepsilon_\ell + v_\ell \sigma_x) \ket{\ell}\bra{\ell}
    \nonumber \\
    & + \sum_{\ell=1}^{N-1} w_\ell \big(\sigma_+ \ket{\ell+1}\bra{\ell} + \sigma_- \ket{\ell}\bra{\ell+1}\big) \ ,
\end{align}
where $v_\ell$ and $w_\ell$ are real intra- and inter-cell hoppings, $\varepsilon_\ell$ is the on-site energy matrix $\varepsilon_\ell = \text{diag}(\varepsilon_\ell^A, \varepsilon_\ell^B)$ of each unit cell $\ell$, the $\sigma$-matrices are Pauli matrices that describe the sublattice space ($A$ and $B$), $\sigma_\pm = (\sigma_x \pm i\sigma_y$)/2 and $\ket{\ell}$ is the state describing the electron at cell $\ell$. In this work, we assume open boundary conditions. Thus, for e.g.\ a chain of $N=3$ dimers, the Hamiltonian matrix has the form
\begin{equation}
    H_\mathrm{SSH} = \begin{pmatrix}
       \varepsilon_1^A & v_1 & 0 & 0 & 0 & 0 \\
       v_1 & \varepsilon_1^B & w_1 & 0 & 0 & 0 \\
       0 & w_1 & \varepsilon_2^A & v_2 & 0 & 0 \\
       0 & 0 & v_2 & \varepsilon_2^B & w_2 & 0 \\
       0 & 0 & 0 & w_2 & \varepsilon_3^A & v_3 \\
       0 & 0 & 0 & 0 & v_3 & \varepsilon_3^B
    \end{pmatrix}.
    \label{eq:HSSH_cell}
\end{equation}
The sublattice structure can be made explicit by relabeling the basis so that all $A$-sublattice amplitudes precede all $B$-sublattice amplitudes (the chiral basis), a permutation of the basis states that leaves the spectrum unchanged. In this basis, the Hamiltonian~\eqref{eq:HSSH_cell} reads
\begin{equation}
       H_\mathrm{SSH} = \begin{pmatrix}
       \varepsilon_1^A & 0 & 0 & v_1 & 0 & 0 \\
       0 & \varepsilon_2^A & 0 & w_1 & v_2 & 0 \\
       0 & 0 & \varepsilon_3^A & 0 & w_2 & v_3 \\
       v_1 & w_1 & 0 & \varepsilon_1^B & 0 & 0 \\
       0 & v_2 & w_2 & 0 & \varepsilon_2^B & 0 \\
       0 & 0 & v_3 & 0 & 0 & \varepsilon_3^B
    \end{pmatrix} = \begin{pmatrix}
        H_{+} & V \\ \\ V^\dagger   & H_{-}
    \end{pmatrix},
    \label{eq:HSSH_chiral}
\end{equation}
where $H_\pm$ are the on-site energy terms that break the chiral symmetry and $V$ is the off-diagonal block that respects this symmetry. Disorder is introduced by drawing $\varepsilon_\ell^{A/B}$, $v_\ell$, $w_\ell$ from independent uniform distributions,
\begin{align}
        \varepsilon_\ell^{A/B} &\in [-W_\varepsilon/2,\, W_\varepsilon/2]\ , \nonumber \\
        v_\ell &\in [v - W_h/2,\, v + W_h/2]\ ,\\
        w_\ell &\in [w - W_h/2,\, w + W_h/2]\ , \nonumber
    \label{eq:disorder_configurations}
\end{align}
where $W_\varepsilon$ and $W_h$ are the strengths of the on-site and hopping disorders, respectively.

\subsection{Symmetry class and bulk topological invariant}

The clean SSH model belongs to symmetry class BDI of the Altland-Zirnbauer  classification~\cite{Kitaev2009}, which is characterized by the simultaneous presence of time-reversal symmetry ($\mathcal{T}$) with $\mathcal{T}^2=+1$, particle-hole symmetry ($\mathcal{C}$) with $\mathcal{C}^2=+1$, and chiral (sublattice) symmetry ($\mathcal{S}$). In one spatial dimension, class BDI carries a $\mathbb{Z}$-valued topological invariant, the one-dimensional \emph{winding number}
\begin{equation}
    \nu = \frac{1}{2\pi i} \int_{\text{BZ}} \mathrm{d}k \;\partial_k \ln \det V(k),
\end{equation}
where BZ stands for Brillouin zone and $V(k)$ is the momentum-space (Bloch) form of the off-diagonal block $V$. In the clean limit, the winding number takes integer values and governs the number of symmetry-protected zero-energy edge modes \cite{Schnyder2008}.

Once disorder is introduced, translational invariance is broken, and the Bloch momentum $k$ ceases to be a good quantum number. The standard winding number is therefore ill-defined for a disordered finite chain, and a local real-space formulation is required to probe the topological phase.

\subsection{The winding marker}

A natural real-space replacement for the winding number in disordered systems is the WM \cite{Bianco2011, MondragonShem2014}. For the SSH chain the WM at cell $\ell$ is defined as
\begin{equation}
    \mathcal{W}(\ell) = 2\langle\ell|\,\Gamma\, P[X,P]\,|\ell\rangle\ ,
    \label{eq:winding_marker_local}
\end{equation}
where $P$ is the projection onto occupied eigenstates corresponding to eigenenergies less than or equal to $0$, $X$ is the position operator referred to the middle of the chain, $\Gamma = \sigma_z\otimes\mathbbm{1}_N$ is the chiral symmetry operator, with $\sigma_z$ acting on the sublattice space and $\mathbbm{1}_N$ the
identity matrix in the space of the $N$ dimers. The bulk-averaged WM is then
\begin{equation}
    \mathcal{W}=\frac{1}{N_{\text{bulk}}}\sum_{\ell\in\text{bulk}}\mathcal{W}(\ell),
    \label{eq:winding_marker_avg}
\end{equation}
where the bulk with $N_{\text{bulk}}$ cells is taken as the central $80\%$ of the chain, discarding a $10\%$ margin at each end to avoid contamination from the boundary states. This spatial average converges to the winding number in the thermodynamic limit and remains well-defined for disordered systems as long as the system has a mobility gap at the Fermi level. However, the WM requires the Fermi projection, that is, all the occupied eigenvectors of $H$. For a generic Hamiltonian this involves a full diagonalization, whose computational cost scales as $O(N^3)$~\cite{GolubVanLoan2013}, and this can become prohibitive for large system sizes or for statistical averaging over many disorder realizations.
\begin{figure*}[tb]
    \centering
    \includegraphics[width=\linewidth]{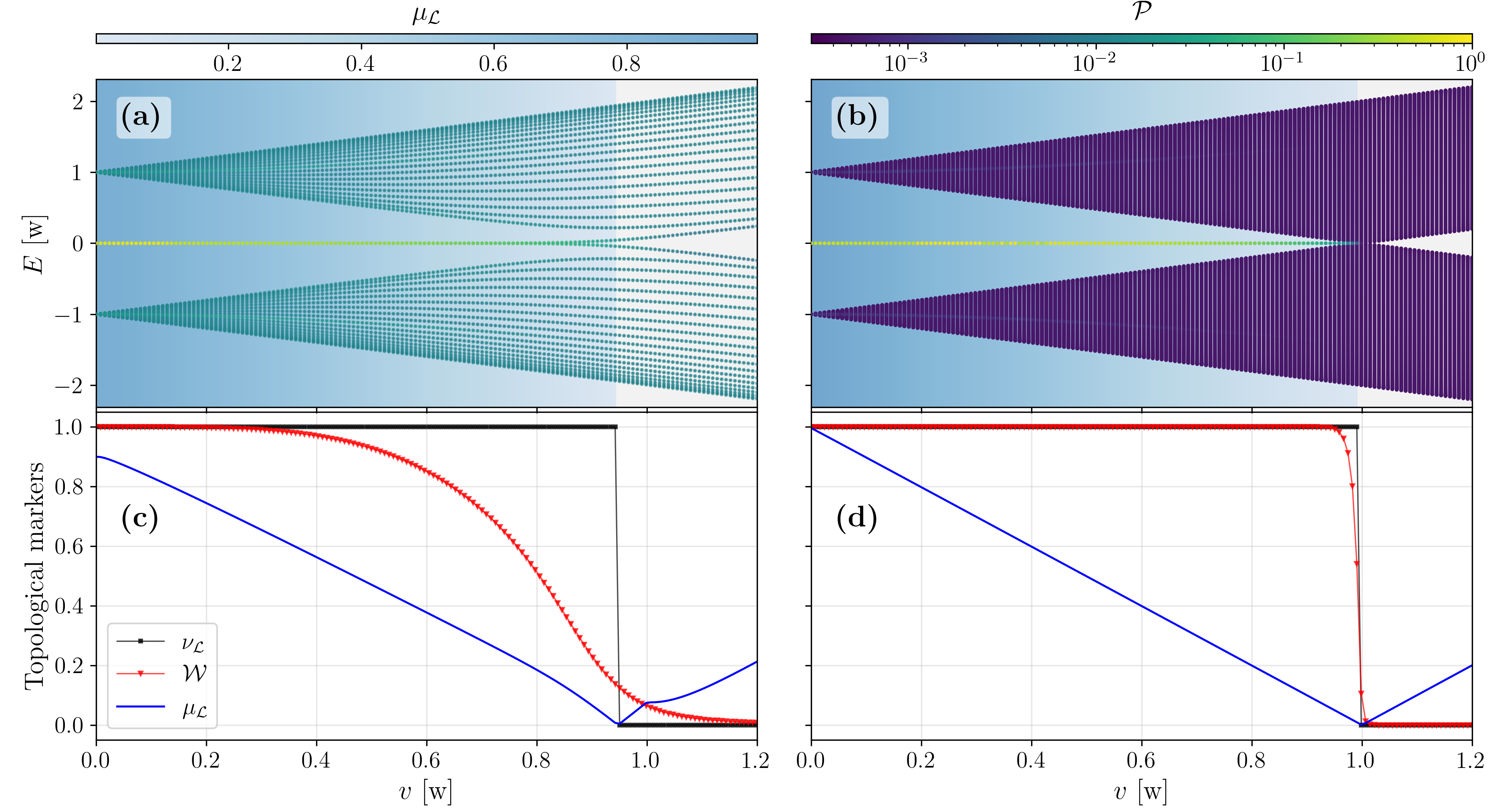}
    \caption{Clean SSH chain. Energy spectrum~(a) and (b) with $w=1$, $N=20$ and $N=500$ respectively. The NIPR $\mathcal{P}$ of the states are represented by the chosen color in each of the dots and the blue background shows the value of the localizer gap $\mu_\mathcal{L}$ (see the color bars for the corresponding numerical values). Topological markers (c) and (d), the WM $\mathcal{W}$ is represented with red triangles and the signature $\nu_\mathcal{L}$ with black squares, and localizer gap $\mu_\mathcal{L}$ (blue line).}
    \label{fig:BasicSSH20}
\end{figure*}

\subsection{The spectral localizer}

A computationally more efficient alternative is the SL, introduced in Refs.~\cite{Loring2015,Loring2017,Loring2020} and extended to approximate symmetries in Ref.~\cite{Doll2020}. Its central idea is that a nontrivial topology is an obstruction to deforming the Hamiltonian $H$ and the position operator $X$ into a pair of commuting operators without closing the gap~\cite{Loring2015,CerjanLoring2024}. The SL combines both operators into a single Hermitian matrix by pairing them with anticommuting matrices that form a representation of a Clifford algebra, in such a way that this obstruction is encoded in the \emph{signature}, i.e., the difference between the numbers of positive and negative eigenvalues of the resulting matrix. The signature is therefore the only spectral information needed to obtain the topological marker: neither the eigenvectors nor the individual eigenvalues of the localizer are required and, in contrast to the WM, no spectral calculation of $H$, such as the Fermi projection, is involved~\cite{LozanoViesca2019}.

For the one-dimensional SSH chain, the SL is the finite-volume, self-adjoint matrix
\begin{equation}\label{eq:localizer}
    \mathcal{L} = \begin{pmatrix}
    H_{+} +\kappa X & V \\
    V^\dagger & H_- {-}\kappa X
    \end{pmatrix}\ ,
\end{equation}
where $\kappa > 0$ is a tuning parameter that balances the spectral scales of $H$ and $X$ and has to meet the condition~\cite{Loring2017, CerjanLoring2024}
\begin{equation}
   \frac{2g}{\|X\|} < \kappa \leq \frac{g^3}{12\|H\|\,\|[X,V]\|},
   \label{eq:Condition_kappa}
\end{equation}
where $g = \|H^{-1}\|^{-1}$ is half the bulk gap, and $\|\cdot\|$ is the operator norm, that is, its  largest singular value. In practice, and consistent with the large~$N$ prescription commonly adopted in the literature, $\kappa$ is chosen to scale as $\kappa\sim 1/N$. These bounds are sufficient but not necessary, and numerical simulations frequently return the correct marker outside them~\cite{Jezequel2026}.

\emph{Signature and topological marker.} The topological marker is extracted from the signature of $\mathcal{L}$,
\begin{equation}
    \nu_\mathcal{L} = -\frac{1}{2}\,\mathrm{Sig}(\mathcal{L}) = \frac{1}{2}\left(n_- - n_+\right)\ ,
    \label{eq:sl_invariant}
\end{equation}
where $n_+$ ($n_-$) is the number of positive (negative) eigenvalues of $\mathcal{L}$. Under the condition stated in Eq.~\eqref{eq:Condition_kappa}, and provided the chiral symmetry is exact ($H_+=H_-=0$, so that $H$ retains the block off-diagonal structure inherited from Eq.~\eqref{eq:HSSH_chiral}) half the signature is guaranteed to equal the winding number $\nu$ of the bulk Hamiltonian~\cite{Loring2017}, up to a sign that depends on the Fourier convention; we choose it so that $\nu_\mathcal{L}=1$ in the topological phase.

\emph{Localizer gap.} A key advantage of the use of the SL is the associated localizer gap
\begin{equation}
    \mu_\mathcal{L} = \min |\lambda_i(\mathcal{L})|\ ,
    \label{eq:localizer_gap}
\end{equation}
being the smallest absolute eigenvalue of $\mathcal{L}$. The signature can only change when an eigenvalue of $\mathcal{L}$ crosses zero and, by Weyl's inequality \cite{Weyl1912, HornJohnson2013}, a Hermitian perturbation $\delta\mathcal{L}$ shifts every eigenvalue by at most $\|\delta\mathcal{L}\|$. Hence, any perturbation with $\|\delta\mathcal{L}\|<\mu_\mathcal{L}$ leaves the signature, and therefore $\nu_\mathcal{L}$, unchanged~\cite{CerjanLoring2022, CerjanLoring2024}. The localizer gap thus plays the role of a topological stability indicator: a large $\mu_\mathcal{L}$ signals that the system lies deep inside the trivial or topological phase, whereas $\mu_\mathcal{L} \to 0$ signals a topological phase transition.

\emph{Tridiagonal form of the localizer.} The chiral basis of Eq.~\eqref{eq:HSSH_chiral} is suitable to analyze the breaking of chiral symmetry, but it destroys the tridiagonal structure that the localizer would otherwise inherit from the Hamiltonian. Since the chiral basis is only a permutation of the cell-ordered one, both yield the same spectrum of $\mathcal{L}$, and in the latter, $\mathcal{L}$ is simply the matrix of Eq.~\eqref{eq:HSSH_cell} with $+\kappa x_\ell$ ($-\kappa x_\ell$) added to the on-site energy of the $A$ ($B$) site of the $\ell$th dimer, i.e., a tridiagonal matrix for every disorder realization. For tridiagonal matrices, the $LDL^\top$ factorization, and hence the signature, requires only $O(N)$ operations~\cite{Sylvester1852}, and the eigenvalues closest to zero can be obtained by bisection at the same computational cost~\cite{Barth1967,Demmel2008}. Performing the calculations in this basis therefore reduces the cost of the SL from $O(N^3)$ to $O(N)$, a dramatic advantage over the WM: even though the eigenvectors of the tridiagonal Hamiltonian can be obtained in $O(N^2)$ operations~\cite{Dhillon1997,DhillonParlettVomel2006}, the dense matrix products needed to build the Fermi projection and to evaluate Eq.~\eqref{eq:winding_marker_local} keeps its cost at $O(N^3)$~\cite{GolubVanLoan2013}, unless the locality of the projector is exploited through approximate schemes~\cite{Varjas2020}.

Together, the signature and the localizer gap provide both a quantitative topological label and a measure of its robustness, without requiring any spectral decomposition of the Hamiltonian.

\subsection{Normalized inverse participation ratio}

To characterize the spatial extent of individual eigenstates we employ the \emph{normalized inverse participation ratio} (NIPR). For a normalized eigenstate $|\psi_n\rangle = \sum_\ell c_{n,\ell} |\ell\rangle$, the conventional inverse participation ratio (IPR) is defined as $P_n = \sum_\ell |c_{n,\ell}|^4$~\cite{Krameri1993, Gao2025}. The NIPR is defined as follows
\begin{equation}
    \NIPR_n = \frac{2NP_n - 1}{2N - 1}\ .
\end{equation}
For a fully localized state, $P_n = 1$ and $\NIPR_n = 1$. For a fully extended state, $P_n = 1/2N$ and $\NIPR_n = 0$. This normalization removes the trivial system-size dependence of the raw IPR and facilitates direct comparison across chains of different lengths.
\begin{figure*}[tb]
    \centering
    \includegraphics[width=\linewidth]{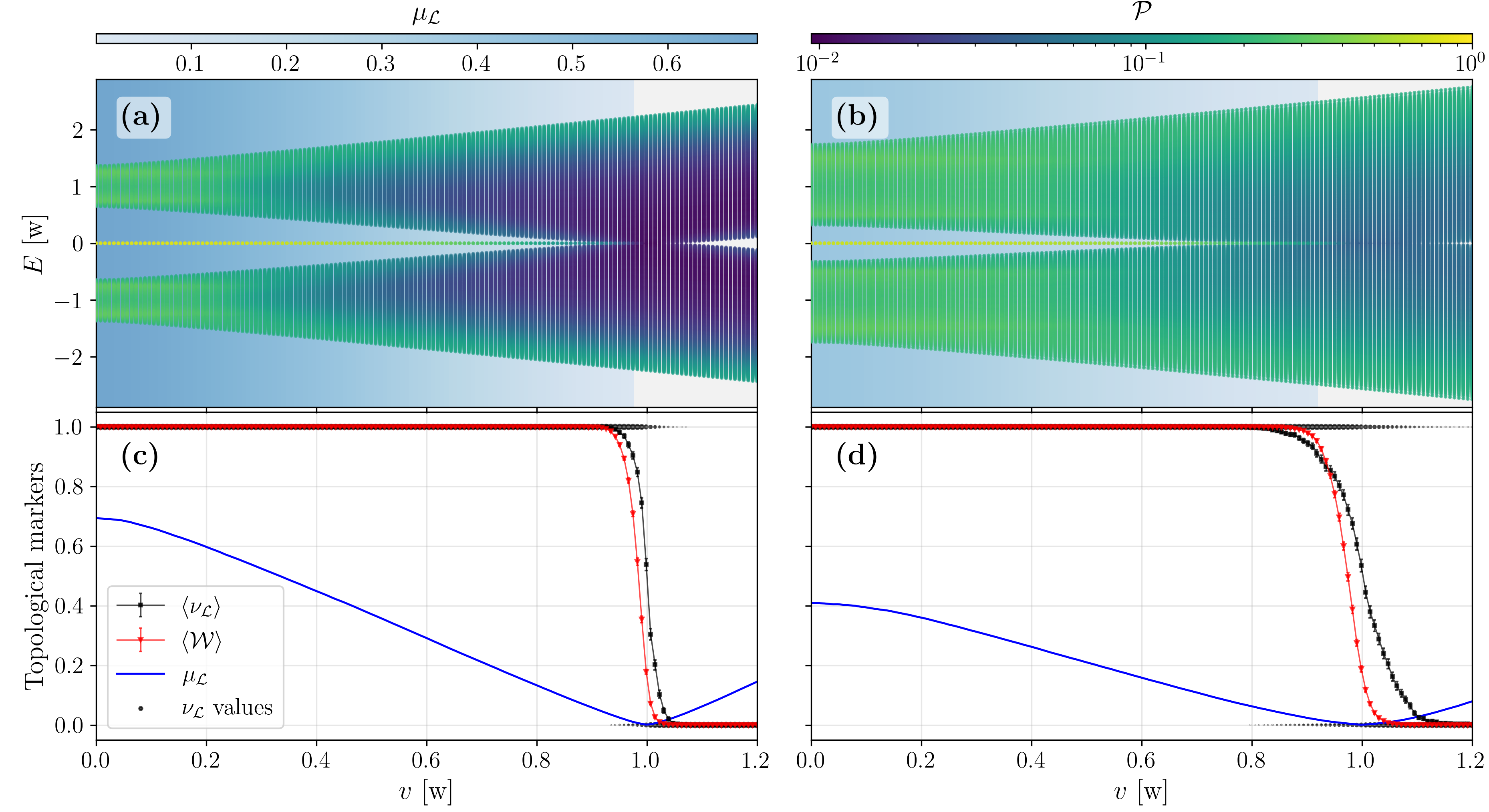}
    \caption{Hopping-disordered SSH chain. Energy spectrum~(a) and (b) with $W_h=0.5$ and $W_h=1.0$ respectively. The values of $\mathcal{P}$ and $\mu_\mathcal{L}$ are represented by the colors given in the color bars as in Fig.\ \ref{fig:BasicSSH20}. Mean topological markers (c) and (d), the WM $\langle\mathcal{W}\rangle$ is represented with red triangles and the mean signature $\langle\nu_\mathcal{L}\rangle$ with black squares, both with their SEM, and median localizer gap $\mu_\mathcal{L}$ (blue line); the black dots represent the value of $\nu_\mathcal{L}$ for individual realizations and their size is proportional to the number of realizations with each value of $\nu_\mathcal{L}$.}
    \label{fig:hopping_weak}
\end{figure*}

\section{The clean SSH chain}\label{sec:section4}

Before introducing disorder, we benchmark the three topological diagnostics against the analytically known phase diagram of the clean SSH chain. Setting $\varepsilon_\ell = 0$ and $v_\ell = v$, $w_\ell = w$ for all $\ell$, the model reduces to the standard SSH chain with uniform intra- and inter-cell hoppings. The topological phase transition occurs at  $|v| = |w|$: the chain is in the topologically non-trivial phase ($\nu_\mathcal{L} = 1$) for $|v| < |w|$ and trivial ($\nu_\mathcal{L} = 0$) for $|v| > |w|$. Additionally, the bulk gap of the chain is given as $g_0=2\,|v-w|$. Throughout this section we fix $w = 1$ as the unit of energy and vary $v$ from $0$ to $1.2$, scanning across the phase transition that happens at $v = 1$ in the thermodynamic limit.

Figs.~\ref{fig:BasicSSH20}~(a) and (b) show the energy spectrum as functions of $v$ for a chain with $N = 20$ and $N = 500$ dimers, respectively. In both cases, two mid-gap states pinned at $E = 0$ are clearly present for $v < w$, corresponding to the symmetry-protected edge modes of the topological phase. These states merge into the bulk bands as $v \to w$ and are absent for $v > w$. For the short chain ($N = 20$), the finite-size hybridization between the two edge modes is already visible as a small splitting of the zero-energy pair away from $E = 0$ even before $v=w$, an effect that is negligible for $N = 500$. To confirm the edge character of the in-gap states we use the NIPR. The two zero-energy states display a large $\NIPR$ deep in the topological phase ($v \ll w$), consistent with exponential localization at the ends of the chain. As $v \to w$ from below, the localization length diverges and the NIPR of the edge states continuously decreases  toward zero, reflecting their delocalization into the bulk at the phase transition. For the shorter chain, the NIPR goes to zero faster than for the longer chain as $v \to w$.

Figures ~\ref{fig:BasicSSH20}~(c) and (d) show the topological markers as functions of $v$. While in the long chain $\mathcal{W}$ and $\nu_\mathcal{L}$ behave similarly and change sharply at $v = w$, the short chain presents a WM that changes smoothly while $\nu_\mathcal{L}$ changes abruptly, but
at a value of $v$ that deviates from the analytically expected transition threshold $v=w$. Both effects are consequences of the finite chain length and can be prevented by considering a sufficiently long chain. For this reason, we will focus on a chain consisting of $N=500$ dimers as our system of study.

\section{The disordered SSH chain}\label{sec:section5}

Having established the behavior of the topological markers in the clean limit, we now focus on disorder and study its effect on the topological phase diagram. The hopping disorder strength, $W_h$, introduces randomness in the intra- and inter-cell hopping amplitudes without breaking chiral symmetry, while an on-site potential disorder strength, $W_\varepsilon$, breaks it as described in Section~\ref{sec:section2}. Each type of disorder has a qualitatively different impact on the topological phase diagram, the bulk gap, and the localization of the eigenstates, as we discuss below.

In both cases, all quantities are computed for $N_\text{real} = 3000$ independent disorder realizations. For the topological markers, $\nu_\mathcal{L}$ and $\mathcal{W}$, we report the mean value, with error bars given by the standard error of the mean (SEM); for all the other quantities, such as the energy spectrum, the NIPR and the localizer gap, we report the median. The tuning parameter of the SL is set to $\kappa = (4|v-w| + \delta)/N$ with $\delta = 10^{-3}$. Apart from $\delta$, this is the lower bound of Eq.~\eqref{eq:Condition_kappa}, with $g=|v-w|$ the bulk gap of the clean chain and $\lVert X\rVert\simeq N/2$; the small $\delta$ keeps $\kappa$ finite at $v=w$, where the clean gap closes and no value of $\kappa$ can satisfy Eq.~\eqref{eq:Condition_kappa}. For each type of disorder and strength, we compute the energy spectrum, the NIPR of the states, the bulk-averaged WM $\mathcal{W}$, and the signature and localizer gap of the SL $\nu_\mathcal{L}$ and $\mu_\mathcal{L}$ respectively, following the same protocol as in the clean case, i.e., an $LDL^T$ factorization for $\nu_\mathcal{L}$ and bisection for $\mu_\mathcal{L}$.
\begin{figure*}[tb]
    \centering
    \includegraphics[width=\linewidth]{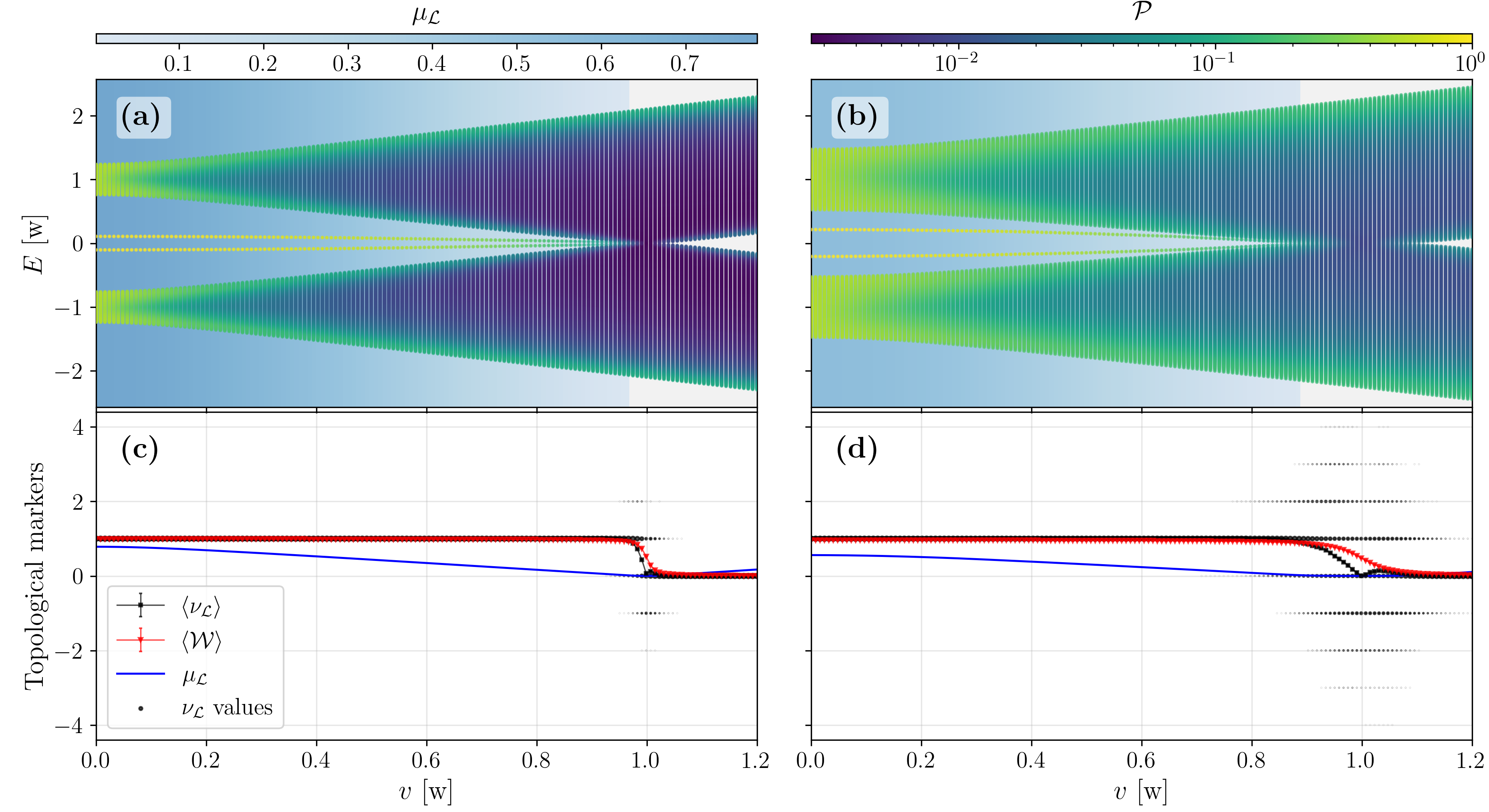}
    \caption{On-site disordered SSH chain. Energy spectrum~(a) and (b) with $W_\varepsilon=0.5$ and $W_\varepsilon=1.0$ respectively. Color bars indicate values of $\mathcal{P}$ and $\mu_\mathcal{L}$ as in Fig.\ \ref{fig:BasicSSH20}. 
    Mean topological markers (c) and (d), the WM $\langle\mathcal{W}\rangle$ is represented with red triangles and the mean signature $\langle\nu_\mathcal{L}\rangle$ with black squares, both with their SEM, and median localizer gap $\mu_\mathcal{L}$ (blue line); the black dots represent the value of $\nu_\mathcal{L}$ for individual realizations and their size is proportional to the number of realizations with each value of $\nu_\mathcal{L}$.}
    \label{fig:onsite_weak}
\end{figure*}

\subsection{Hopping disorder}
\label{sec:hopping}

For hopping disorder the block structure of Eq.~\eqref{eq:HSSH_chiral} is retained for every disorder realization, and the theoretical guarantee behind Eq.~\eqref{eq:sl_invariant} remains valid throughout the scan in $v$.

Figures~\ref{fig:hopping_weak}(a) and (b) show the energy spectrum and the NIPR of the eigenstates for $W_h = 0.5$ and $W_h = 1$, respectively. Hopping disorder has two main effects on the bulk states. First, the bulk bands broaden. Second, the bulk states become localized, as signaled by the increase of their NIPR with respect to the clean chain. This increase is more evident for the states with larger $|E|$ and for small values of $v$. This behavior is consistent with Anderson localization, according to which all states of a one-dimensional disordered system are localized~\cite{Anderson1958}. Finally, since chiral symmetry is preserved, the edge states remain pinned at $E = 0$ for $v < w$ in every realization, up to the exponentially small finite-size splitting

The corresponding topological markers are shown in Figs.~\ref{fig:hopping_weak}(c) and (d). For $W_h = 0.5$, $\langle \nu_\mathcal{L} \rangle$ and $\langle \mathcal{W} \rangle$ remain in close agreement over the full range of $v$, and the transition remains sharp, only slightly rounded compared to the clean case, while the median localizer gap $\mu_\mathcal{L}$ decays approximately linearly with $v$, following the shape of its clean-limit curve, although from a lower value. For $W_h = 1$, the transition becomes noticeably smoother, and $\mu_\mathcal{L}$ develops a pronounced dip around $v \approx w$, signaling a full closing of the localizer gap. Since chiral symmetry is exact, all individual signatures take the values 0 or 1, so that $\langle \nu_\mathcal{L} \rangle$ directly gives the fraction of topological realizations.

Interestingly, individual disorder realizations can remain topological ($\nu_\mathcal{L}=1$) even for $v>w$ (see Fig.~\ref{fig:hopping_weak}~(d)), nominally in the trivial phase, and this behavior is captured consistently by both the SL and the WM. This can be understood as a consequence of local random dimerization: hopping disorder distributes $v_\ell$ and $w_\ell$ at random, so that some regions of the chain satisfy $v_\ell<w_\ell$ even when the nominal value of $v$ lies in the trivial regime. When such regions are sufficiently extended and contiguous, the chain as a whole behaves as topological, despite its nominal parameters suggesting otherwise. The fact that this effect manifests itself equally in both $\nu_\mathcal{L}$ and $\mathcal{W}$ suggests that it originates from the intrinsic bulk physics of the disordered chain, rather than being an artifact specific to either topological marker.

A closer comparison reveals a systematic difference between the two markers. For both $W_h$ values,  $\langle\nu_\mathcal{L}\rangle$ crosses $1/2$ at $v\simeq w$, whereas $\langle\mathcal{W}\rangle$ does so at slightly smaller $v$ ($\simeq0.985$ for $W_h=0.5$ and $\simeq0.975$ for $W_h=1$). Since disorder of equal strength on both hoppings leaves the critical point at $v=w$~\cite{MondragonShem2014}, the spectral signature locates the transition correctly, its width reflecting the finite size of the chain, while the WM places it at slightly smaller $v$.

\subsection{On-site disorder}
\label{sec:onsite}

Unlike hopping disorder, on-site disorder explicitly breaks chiral symmetry, so that $H_\pm\neq 0$ for every disorder realization. For real hoppings and on-site energies, the Hamiltonian therefore belongs to symmetry class AI, which is topologically trivial in one dimension. Consequently, the theoretical guarantee underlying Eq.~\eqref{eq:sl_invariant}, which relies on the exact preservation of the block structure in Eq.~\eqref{eq:HSSH_chiral}, is no longer formally valid at any point along the scan in $v$, in contrast to the hopping-disordered case discussed above. Whether the signature nevertheless retains its chiral-limit values is determined by a competition between two scales: the magnitude of the chirality-breaking blocks $H_\pm$ and the localizer gap $\mu_{\mathcal{L}}$. Since the signature of $\mathcal{L}$ can change only when an eigenvalue crosses zero, a symmetry-breaking perturbation that is too weak to close the localizer gap leaves the signature unchanged from its chiral-limit value: $\nu_\mathcal{L}=1$ for $v<w$ and $\nu_\mathcal{L}=0$ for $v>w$. Thus, on-site disorder does not necessarily change the signature, consistently with the observation that on-site disorder largely preserves the chiral character of SSH bound states for weak to moderate disorder strengths~\cite{Scollon2020}. The signature departs from its chiral-limit values only when the symmetry-breaking scale becomes sufficiently large relative to the localizer gap, either because the former increases or because the latter decreases.

Figures~\ref{fig:onsite_weak}(a) and ~\ref{fig:onsite_weak}(b) show the energy spectrum and the NIPR for $W_\varepsilon = 0.5$ and $W_\varepsilon = 1$, respectively. As for hopping disorder, the bulk bands broaden and the bulk states become localized, with a NIPR increase that is again more evident for the states with larger $|E|$ and for small values of $v$. Unlike the hopping-disordered case, however, and more relevant for the topological characterization, the edge states are no longer pinned at $E = 0$: since the on-site energies break chiral symmetry, they shift the energies of the edge states away from zero, lifting their degeneracy in every realization.

The corresponding topological markers are shown in Figs.~\ref{fig:onsite_weak}(c) and (d). For $W_\varepsilon=0.5$, $\langle\nu_\mathcal{L}\rangle$ and $\langle\mathcal{W}\rangle$ agree over most of the range of $v$. Close to the limiting situation $v\approx w$, however, the localizer gap closes and the signature starts to fail: about 13\,\% of the realizations at $v\approx w$ yield values outside the two permissible values of $0$ and $1$, a failure that is more apparent in the individual signatures than in $\langle\nu_\mathcal{L}\rangle$. In this region, the chirality-breaking blocks are no longer small compared with $\mu_{\mathcal{L}}$, and Eq.~\eqref{eq:sl_invariant}, the marker of the chiral BDI class, is being applied to a Hamiltonian outside that class. The localizer gap also decays faster than in the clean or hopping-disordered cases, reflecting the absence of an exact protecting symmetry. For $W_\varepsilon=1$, the region where the signature fails widens considerably: for $N=500$ more than 1\,\% of the realizations fail for $0.85\lesssim v\lesssim1.14$, and up to 36\,\% at $v\simeq w$. Deep in the topological phase, the localizer gap is still sizable ($\mu_\mathcal{L}\simeq0.56$ at $v=0$) and the signature is correct, but around $v=w$, $\mu_\mathcal{L}$ becomes small over a broad window, and the stronger symmetry breaking strength displaces more eigenvalues of $\mathcal{L}$, so that the number of wrong signatures become larger: individual realizations yield values several units away from 0 and 1 (see Fig.~\ref{fig:onsite_weak}~(d)). Because $\langle\nu_\mathcal{L}\rangle$ includes these values, it is no longer a meaningful average there, while $\langle\mathcal{W}\rangle$ stays between 0 and 1 and decays smoothly across the same range.

In both cases, the signature remains a well-defined integer, since $\mathcal{L}$ is still Hermitian and invertible, but once $H_\pm\neq0$, it is no longer guaranteed to count the number of protected edge-state pairs. Section~\ref{sec:error_fit} makes this quantitative: failures appear only when the localizer gap becomes small, and their frequency grows with the strength of the chirality breaking, from the minor deviations observed at $W_\varepsilon=0.5$ to their pronounced enhancement at $W_\varepsilon=2$.

\section{A phenomenological threshold}
\label{sec:error_fit}

To quantify the reliability of the SL in the presence of chiral-symmetry breaking, we analyse the fraction of disorder realizations that produce erroneous values of the localizer signature $\nu_\mathcal{L}$. A realization is classified as erroneous whenever $v_\mathcal{L}\neq 0,1$, since an SSH chain can only exhibit the trivial ($v_\mathcal{L}=0$) or topological ($v_\mathcal{L}=1$) phase. Values such as $v_\mathcal{L}=-1, +2, \ldots$, therefore indicate a breakdown of the localizer formula rather than a genuine topological phase transition.

\begin{figure}[t]
  \centering
  \includegraphics[width=\linewidth]{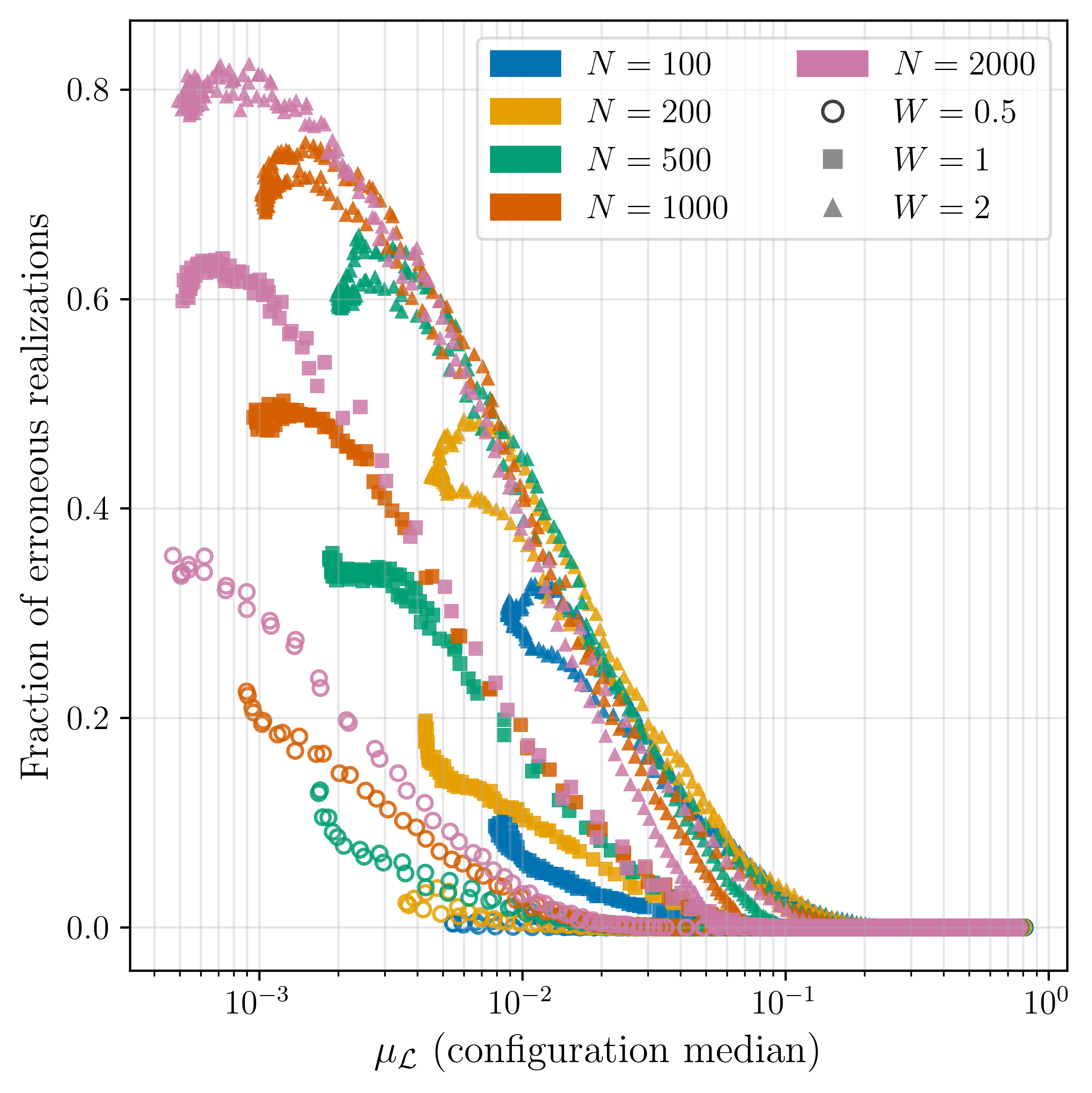}
  \caption{Fraction of erroneous realizations ($\nu_\mathcal{L}\notin \{0,1\}$) versus the median localizer gap of each configuration. Colors: chain length $N$; symbols: disorder strength $W_\varepsilon$.}
  \label{fig:error_fraction}
\end{figure}

For each configuration, defined by a chain length $N=100\text{--}2000$ and disorder strength $W_\varepsilon=0.5$, $1$, or $2$, we computed the error fraction $F$ from $3000$ disorder realizations together with the median localizer gap $\mu_\mathcal{L}$.
Figure~\ref{fig:error_fraction} shows the resulting error fractions as a function of $\mu_\mathcal{L}$. Two trends are immediately apparent. First, errors only appear once the localizer gap becomes sufficiently small. Second, stronger disorder produces larger error fractions, while the onset of failures shifts to smaller values of $\mu_\mathcal{L}$ as the system size increases. Conversely, a small gap alone is not enough: for $W_\varepsilon=0.1$ no errors appear even at comparably small gaps. These observations suggest that reliability is controlled both by the strength of the symmetry-breaking perturbation and by the protection provided by the localizer gap.

To describe the numerical data, we introduce a phenomenological model with two independent failure mechanisms.

\subsection{Collective failures}

The first mechanism assumes that chiral-symmetry breaking perturbs many localizer eigenvalues simultaneously. As a result, the localizer signature fluctuates around its expected value, either $0$ or $1$, with a characteristic width
\begin{equation}
    S = \frac{a\|H_{\rm break}\|_F} {1+\left(N \mu_\mathcal{L}/x_0\right)^p}, \label{eq:S}
\end{equation}
where
\begin{equation}
    \|H_{\rm break}\|_F = \left( \|H_+\|_F^2+\|H_-\|_F^2 \right)^{1/2}
\end{equation}
measures the total strength of chiral-symmetry breaking with $||\cdot||_F$ denoting the Frobenius norm \cite{HornJohnson2013}, where $a$ sets how strongly the chiral-symmetry breaking spreads the signature when the localizer gap offers no protection. The denominator suppresses these fluctuations when the quantity $N\mu_\mathcal{L}$ is large. We therefore interpret $N\mu_\mathcal{L}$ as a measure of the protection provided by the localizer gap and $x_0$ is the value of $N\mu_\mathcal{L}$ at which the gap starts to protect the signature. Finally, $p$ controls how sharply this protection sets in.

Assuming Gaussian fluctuations of width $S$, an error occurs whenever the fluctuating value leaves the interval $[-1/2,3/2]$, that is, the range that would still round to one of the physically allowed values $0$ or $1$. The corresponding probability is
\begin{equation}
     P_{\mathrm{col}} = \Phi\!\left(-\frac{1}{2S}\right) + \Phi\!\left(-\frac{3}{2S}\right),
     \label{eq:Pcol}
\end{equation}
where $\Phi$ denotes the cumulative distribution function of the normal distribution~\cite{JohnsonKotz1994}.

\subsection{Local failures}

Inspection of individual realizations reveals a second type of error. These events typically change $v_\mathcal{L}$ by a single unit, producing values such as $-1$ or $2$, and are associated with unusually small localizer gaps. This behavior suggests a local loss of protection rather than a collective rearrangement of the entire localizer spectrum.

Rather than attempting a microscopic derivation of the failure rate, we seek a phenomenological description that captures the observed dependence on the strength of symmetry breaking, system size, and localizer gap. The numerical data suggest that local failures become more frequent for stronger symmetry breaking and rapidly increase as the localizer gap decreases.
We therefore model local failures as independent rare events occurring with an average rate $\lambda$. Under this assumption, the number of local failures follows Poisson statistics, so that the probability of observing at least one failure is
\begin{equation}
    P_{\rm loc} = 1-e^{-\lambda}.
    \label{eq:Ploc}
\end{equation}
We parameterize the rate as
\begin{equation}
    \lambda = r_0 \left(\frac{\|H_{\rm break}\|_F} {0.4\sqrt N} \right)^{m} e^{-\sqrt{\mu_{\mathcal{L}}/\mu_r}},
\end{equation}
where $\|H_{\rm break}\|_F/\sqrt N$ measures the typical symmetry breaking per site, $r_0$ sets the overall rate of local failures (its value for $W_\varepsilon\simeq1$ when the gap vanishes), $m$ controls how fast the rate grows with the strength of the disorder, and $\mu_r$ is the gap scale above which local failures are suppressed. Thus, stronger local symmetry breaking and weaker localizer protection both increase the probability of a local failure.
This mechanism naturally produces the most commonly observed erroneous values, $v_\mathcal{L}=-1$ and $v_\mathcal{L}=2$, since a local failure is expected to modify the signature by only a small amount, corresponding to a change of approximately one unit in the localizer signature.

\subsection{Total error probability}

\begin{figure}[bt]
  \centering
  \includegraphics[width=\linewidth]{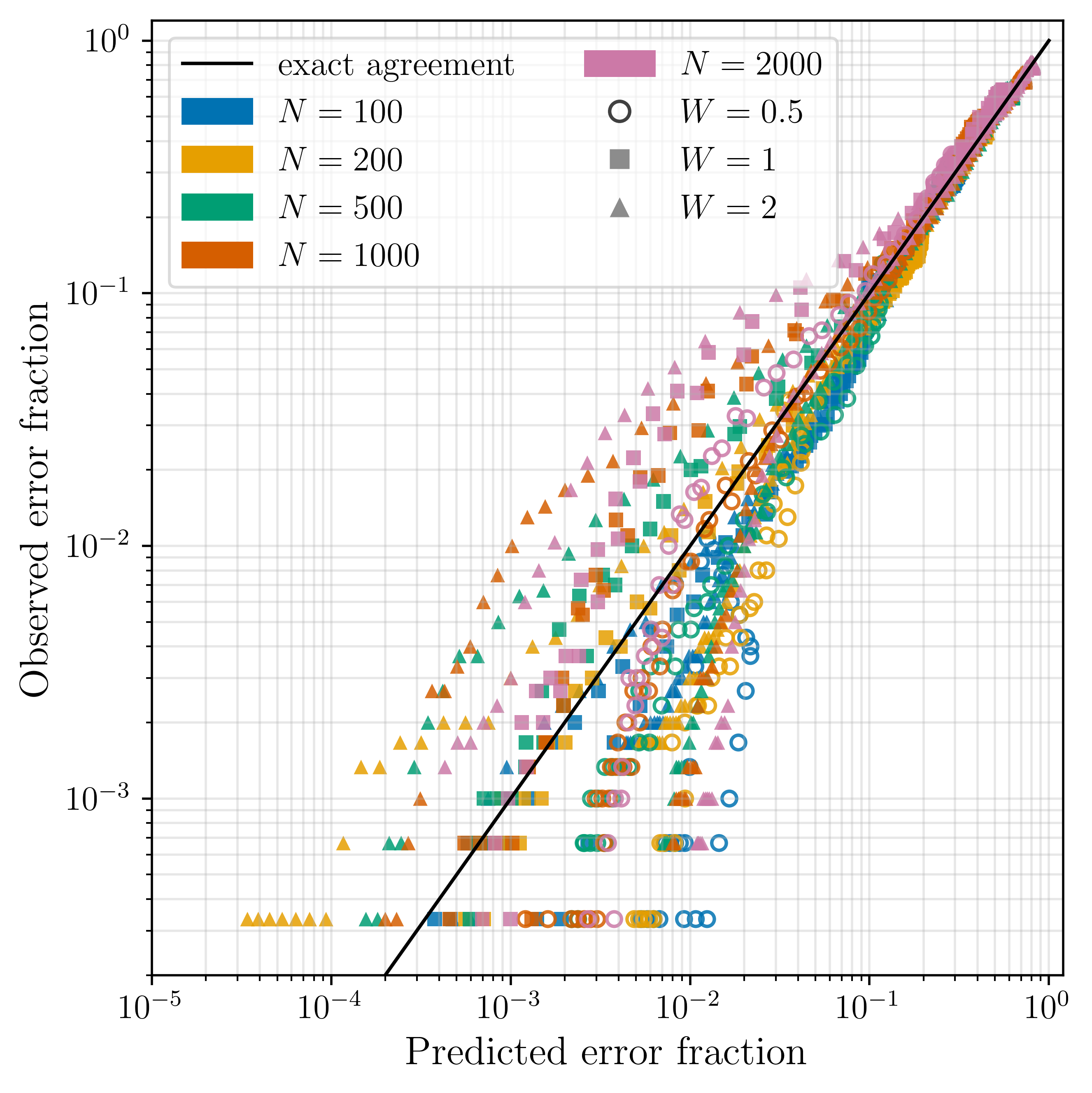}
  \caption{Observed versus predicted error fraction, Eq.~\eqref{eq:Ftotal}, on logarithmic axes, for the configurations with at least one error. Solid line: exact agreement; grey band: agreement within a factor of $2$. Colors and symbols as in Fig.~\ref{fig:error_fraction}.}
  \label{fig:error_fit}
\end{figure}

Assuming that the collective and local mechanisms act independently, the total error fraction is
\begin{equation}
    F = 1- (1-P_{\rm col}) (1-P_{\rm loc}). \label{eq:Ftotal}
\end{equation}
The six parameters $a$, $x_0$, $p$, $r_0$, $m$, and $\mu_r$ were obtained by simultaneously fitting all measured error fractions using a binomial likelihood function. The resulting values, with their $95\,\%$ confidence intervals obtained by refitting resampled sets of configurations, are listed in Table~\ref{tab:fitparameters}.
\begin{table}[tb]
  \centering
  \caption{Fitted parameters of Eqs.~\eqref{eq:S}--\eqref{eq:Ftotal}.}
  \label{tab:A1}
  \label{tab:fitparameters}
  \begin{tabular}{lll}
    \hline
    Parameter & Value & 95\,\% interval \\
    \hline
    $a$     & 0.0920 & 0.0886--0.0949 \\
    $x_0$   & 6.32   & 5.81--6.73     \\
    $p$     & 0.96   & 0.93--0.99     \\
    $r_0$   & 0.210  & 0.181--0.242   \\
    $m$     & 1.52   & 1.43--1.62     \\
    $\mu_r$ & 0.0032 & 0.0028--0.0035 \\
    \hline
  \end{tabular}
\end{table}
Figure~\ref{fig:error_fit} compares the predicted error fractions with the numerical data. The agreement is excellent, with $R^2=0.993$ across all configurations. While the model is phenomenological rather than derived from first principles, it captures the observed dependence of the error rate on system size, disorder strength, and localizer gap throughout the parameter range considered. The fitted model also provides a practical reliability criterion. Table~\ref{tab:thresholds} lists the minimum median localizer gap required for the predicted error fraction to remain below $5\%$. Over the parameter range studied here, a conservative rule of thumb is that $\mu_\mathcal{L} \gtrsim 0.1$ guarantees reliable localizer signatures, whereas substantially smaller gaps should be treated with caution.
\begin{table}[tb]
  \centering
  \caption{Minimum median localizer gap $\mu_{\mathcal{L}}$ for a predicted error fraction below 5\,\%.}
  \label{tab:A2}
  \label{tab:thresholds}
  \begin{tabular}{llllll}
    \hline
    $W_\varepsilon$ & $N=100$ & $N=200$ & $N=500$ & $N=1000$ & $N=2000$ \\
    \hline
    0.5 & 0.00064 & 0.0025 & 0.0067 & 0.0074 & 0.0068 \\
    1   & 0.022   & 0.027  & 0.026  & 0.022  & 0.018  \\
    2   & 0.096   & 0.084  & 0.064  & 0.051  & 0.040  \\
    \hline
  \end{tabular}
\end{table}

\section{Conclusions}\label{sec:conclusions}

We have bench-marked the SL against the real-space WM in a disordered SSH chain, under hopping disorder, which preserves chiral symmetry, and on-site disorder, which breaks it. In the clean limit and under hopping disorder, both diagnostics agree closely, including the appearance of disorder-induced topological realizations beyond the nominally trivial regime ($v>w$). Remarkably, the SL achieves this at a lower computational cost. For generic Hamiltonians the gain is a constant factor, since the signature follows from an $LDL^\top$ factorization and Sylvester's law of inertia rather than from a full diagonalization. For the SSH chain, however, the localizer inherits the tridiagonal structure of the Hamiltonian in the cell-ordered basis, so that both the signature and the localizer gap can be obtained in $O(N)$ operations, whereas the dense matrix products required by the WM keep its cost cubic.

Under on-site disorder, the Hamiltonian belongs to class AI, for which no protected invariant exists in one dimension. The localizer signature remains close to its chiral-limit values as long as the chirality-breaking blocks $H_\pm$ stay small compared with the localizer gap $\mu_{\mathcal{L}}$. Once this requirement is not fulfilled, individual realizations can return spurious integer signatures beyond the two permissible values $0$ and $1$, signaling a breakdown of Eq.~\eqref{eq:sl_invariant} rather than a change of topology. In that case, the WM is no longer quantized, and its average becomes a continuous measure of the surviving chiral topology rather than the fraction of topological realizations~\cite{MondragonShem2014,ProdanSchulzBaldes2016}. We characterized this breakdown quantitatively, with a two-mechanism statistical model reproducing the observed error fractions and yielding an explicit threshold on $\mu_{\mathcal{L}}$ below which the signature should not be trusted.

Overall, the SL is, in the regimes studied here, at least as reliable as the WM while being computationally less demanding and providing $\mu_{\mathcal{L}}$ as a built-in robustness measure. However, this advantage has limitations: outside its symmetry class, the method can return integer-valued but nonphysical signatures, and its use requires the reliability criterion on the median localizer gap developed in Sec.~\ref{sec:error_fit}.

\begin{acknowledgments}
We thank Hermann Schulz-Baldes for useful discussions regarding the spectral localizer.
D.M.\ would like to thank the Theoretical Physics Research Group at the Department of Physics in Warwick for the hospitality during an extended research visit in 2025 and acknowledges financial support from the Comunidad de Madrid (Consejería de Educación, Ciencia y Universidades) under the Predoctoral Research Training Program (Grant No. PIPF-2023/TEC-30208).
Work in Madrid has been supported by the Agencia Estatal de Investigación (Grants PID2022-136285NB-C31 and PID2025-167704NB-C21). R.P.A.L.\ acknowledges financial support from BG23/00151 action (MCINU and UCLM, Spain).

\end{acknowledgments}

\bibliography{references}

\end{document}